\documentclass[aps,prd,nofootinbib,10pt,tightenlines,preprintnumbers,notitlepage,longbibliography,superscriptaddress]{revtex4-2}
\usepackage{graphicx}
\usepackage{amsmath}
\usepackage{amsfonts}
\usepackage[colorlinks=true,citecolor=blue,urlcolor=black,filecolor=black,runcolor=black,linkcolor=black]{hyperref}
\usepackage{appendix}
\usepackage{setspace}
\usepackage{slashed}
\usepackage{bm}
\usepackage{etoolbox}
\makeatletter
\patchcmd{\section}{0.8cm \@plus1ex \@minus .2ex}{15pt plus 2pt minus 2pt}{}{\errmessage{section spacing}}
\patchcmd{\section}{0.5cm}{8pt}{}{\errmessage{section spacing}}
\patchcmd{\subsection}{.8cm \@plus1ex \@minus .2ex}{12pt plus 2pt minus 2pt}{}{\errmessage{subsection spacing}}
\patchcmd{\subsection}{.5cm}{6pt}{}{\errmessage{subsection spacing}}
\patchcmd{\@makecaption}{\small\rmfamily}{\normalsize\rmfamily}{}{\errmessage{caption size}}
\makeatother

\usepackage{tabularx}
\newcolumntype{C}{>{\centering\arraybackslash}X}
\newcolumntype{R}{>{\raggedleft\arraybackslash}X}

\usepackage[usenames, dvipsnames]{color}
\usepackage[normalem]{ulem}
\usepackage{xcolor}

\definecolor{vchR}{HTML}{C2185B}
\definecolor{vchG}{HTML}{008A2E}
\definecolor{vchP}{HTML}{7B1FA2}
\definecolor{vchC}{HTML}{0097A7}
\definecolor{vchS}{HTML}{E65100}

\AtBeginDocument{\pdfstringdefDisableCommands{}}
\usepackage{fontawesome5}
\usepackage{orcidlink}
\newcommand{\dd}{{\rm d}}

\newcommand{\be}{\begin{eqnarray}}

\newcommand{\ee}{\end{eqnarray}}

\definecolor{firebrick}{HTML}{B22222}
\definecolor{darkgreen}{HTML}{006400}

\usepackage{multirow}
\usepackage{booktabs}

\AtBeginDocument{\raggedbottom}

\newcommand{\perimeter}{Perimeter Institute for Theoretical Physics, 31 Caroline St N, Waterloo, ON N2L 2Y5, Canada}

\graphicspath{ {plots/} }

\makeatletter
\def\frontmatter@preabstractspace{11pt}
\def\frontmatter@abstractwidth{432pt}
\makeatother

\begin{document}
\clubpenalty=8500\widowpenalty=8500

\title{Probing halo gas with \texorpdfstring{Mg\,II}{Mg II} absorption in DESI DR1 quasar spectra}

\author{Selim~C.~Hotinli\orcidlink{0000-0003-0061-8188}}
\email{shotinli@perimeterinstitute.ca}
\affiliation{\perimeter}

\begin{abstract}
We use Data Release 1 of the Dark Energy Spectroscopic Instrument to measure Mg\,II absorption around galaxies at $0.3<z<1.6$,
stacking the spectra of background quasars in the rest frames of the foreground galaxies.
We fit the contributions of the host halo and neighboring halos to the mean excess absorption.
We measure the host halo contribution with signal-to-noise ratios of $13.7$, $15.3$ and $12.5$ for galaxies in the Bright Galaxy Survey (BGS), luminous red galaxies (LRGs) and emission-line galaxies (ELGs), respectively.
For LRG and ELG samples with similar mean redshifts, our measurements agree within the uncertainties at $25$--$40$\,kpc, while we find stronger absorption around LRGs at $100$--$158$\,kpc.
For the BGS galaxies, we use H$\alpha$ emission as an indicator of recent star formation.
Within bins of stellar mass and redshift, we split the BGS sample at the median H$\alpha$ equivalent width and find about twice as much Mg\,II absorption around the stronger H$\alpha$ emitters
at $25$--$100$\,kpc.
We find no comparable enhancement at $100$--$400$\,kpc.
\end{abstract}

\maketitle
\setlength{\parskip}{1.15pt plus 0.3pt minus 0.2pt}
\setlength{\textfloatsep}{13pt plus 2pt minus 2pt}
\setlength{\floatsep}{13pt plus 2pt minus 2pt}
\setlength{\intextsep}{13pt plus 2pt minus 2pt}
\setlength{\abovecaptionskip}{7pt}
\setlength{\belowcaptionskip}{2pt}
\setlength{\abovedisplayskip}{9pt plus 2pt minus 2pt}
\setlength{\belowdisplayskip}{9pt plus 2pt minus 2pt}
\typeout{Paper width \the\linewidth, body size \the\baselineskip\space leading.}

\setlength{\skip\footins}{12pt plus 3pt minus 5pt}
\section{Introduction}\label{sec:intro}

Many nearby galaxies have been forming stars for much longer than their present supply of interstellar gas would last at the current star formation rate~\citep{Tumlinson:2017CGM}. Galaxies can replenish this supply by accreting gas from the cosmic web through the circumgalactic medium (CGM). In turn, galactic winds driven by stellar feedback and by active galactic nuclei (AGN) carry metal-enriched gas from galaxies into the CGM and some of this gas can subsequently fall back onto the galaxy~\citep{Tumlinson:2017CGM,Faucher-Giguere:2023lgr}.

Hydrodynamical simulations show that stellar and AGN feedback can redistribute gas within and beyond dark matter halos, modifying the clustering of matter on scales much larger than the galaxies themselves~\citep{vanDaalen:2011xb,Chisari:2019tus}. Uncertainties in modeling baryonic feedback limit the cosmological information we can extract from measurements of weak gravitational lensing on small scales~\citep{Chisari:2019tus}. At the same time, cosmological surveys allow us to study how gas is distributed around galaxies~\citep{SDSS-III:2013rno,Lan:2018oqe,Chen:2025DESIMgII}. Absorption lines of different ions in the spectra of background quasars, for example, probe the CGM over a wide range of densities and temperatures~\citep{Chen:2017Massive,Tumlinson:2017CGM,Faucher-Giguere:2023lgr}, and these measurements complement studies of the distribution of free electrons around galaxies using the kinematic Sunyaev--Zel'dovich (kSZ) effect~\citep{AtacamaCosmologyTelescope:2020wtv,Hadzhiyska:2024qsl,Hotinli:2026zne}.

A particularly accessible observable for ground-based spectroscopic surveys is the doublet of singly ionized magnesium, Mg\,II $\lambda\lambda2796,2803$~\citep{SDSS-III:2013rno,Huang:2021MgII}, which commonly traces cool ($\sim10^4$\,K), photoionized gas~\citep{Chen:2010ys,Huang:2021MgII}. At intermediate redshifts, the doublet falls in the optical band. Early spectroscopic surveys identified galaxies at the redshifts of Mg\,II absorbers in quasar spectra~\citep{Bergeron:1991MgII,Steidel:1994ku}. By selecting galaxies independently of the absorption, we can also measure the fraction of sightlines with detectable Mg\,II as a function of projected separation and galaxy properties~\citep{Chen:2008uf,Chen:2010ys,Huang:2021MgII}. Mg\,II absorption is seen even around luminous red galaxies, which are generally thought to have little ongoing star formation~\citep{Gauthier:2009nj,Gauthier:2010in,Gauthier:2011fh,Huang:2016LRG,Chen:2018COSLRG}.

One interesting aspect is how the cool gas traced by Mg\,II is related to star formation. A larger supply of cool gas may sustain a higher star formation rate, and star formation can in turn drive metal-enriched gas into the CGM~\citep{Chen:2010aw,Bordoloi:2011wc,Lan:2018oqe}. H.-W.~\citet{Chen:2010aw} found that the characteristic extent of the Mg\,II absorbing gas increases with stellar mass. We would therefore like to compare galaxies with different star formation rates at similar stellar masses. One indicator of recent star formation is H$\alpha$ emission in the spectrum of the foreground galaxy~\citep{Kennicutt:2012ea,Chen:2010aw}. Among isolated galaxies of similar stellar mass, \citet{Huang:2021MgII} detected Mg\,II along a larger fraction of sightlines near the stronger H$\alpha$ emitters.

By averaging (stacking) many quasar spectra in the rest frames of the foreground galaxies, we can measure how the mean Mg\,II absorption varies with projected separation, including the contribution from lines too weak to detect individually~\citep{SDSS-III:2013rno,Lan:2018oqe}. The mean absorption depends both on the incidence of Mg\,II and on the strength of the absorption along individual sightlines~\citep{Chen:2017Massive,Anand:2021SDSS}.

Spectroscopic surveys designed to map the large-scale structure of the Universe provide both the foreground galaxies and the background quasars~\citep{SDSS-III:2013rno,Lan:2018oqe,DESI:2025fxa}, and with the Dark Energy Spectroscopic Instrument (DESI) we have enough pairs to study the dependence of absorption on star formation activity in narrow bins of stellar mass~\citep{Chen:2025DESIMgII,Ng:2025wpi,Chen:2026CoolCGM}. Using the DESI Early Data Release, for example, Z.~\citet{Chen:2025DESIMgII} found that, at similar stellar mass, emission-line galaxies with higher star formation rates show stronger Mg\,II absorption at small projected separations.

Stacking also allows us to measure the much weaker signal at large projected separations. Using the Sloan Digital Sky Survey, \citet{SDSS-III:2013rno} measured the cross-correlation of luminous red galaxies with Mg\,II absorption from tens of kpc to beyond $10$\,Mpc~\citep[see also][]{Perez-Rafols:2014zxa,eBOSS:2019mbs}. On Mpc scales, much of this correlation is expected to arise from gas in neighboring halos~\citep{SDSS-III:2013rno}. Even a sightline passing close to a foreground galaxy can intersect one of these halos.

This is the first in a series of papers on absorption line measurements with DESI. In this paper, we focus on Mg\,II absorption in the spectra of background quasars. We use the first data release of DESI (DR1)~\citep{DESI:2025fxa} to measure the absorption profiles around galaxies in the Bright Galaxy Survey (BGS), luminous red galaxies and emission-line galaxies. In order to isolate the absorption correlated with the galaxies, we subtract the mean absorption around random points drawn from the same survey footprint. We jointly fit the contributions to this excess from the host halo (the one-halo term) and from neighboring halos (the two-halo term), and measure the one-halo amplitude with signal-to-noise ratios ranging from $12.5$ to $15.3$.

For BGS, we also use the spectra of the foreground galaxies to measure the strength of H$\alpha$ emission relative to the continuum, i.e., the H$\alpha$ equivalent width. We divide the galaxies at the median H$\alpha$ equivalent width within bins of stellar mass and redshift. At projected separations of $25$--$100$\,kpc alone, we have nearly $9000$ galaxy--quasar pairs for this comparison. Comparing the two stacks directly, we find about twice as much Mg\,II absorption around the stronger H$\alpha$ emitters.

The remainder of this paper is organized as follows. In Sec.~\ref{sec:prelim} we define the mean excess absorption and in Sec.~\ref{sec:pipeline} we describe how we measure it. We describe the DESI samples in Sec.~\ref{sec:data} and our model for the absorption profiles in Sec.~\ref{sec:profile_model}. We present our results and consistency tests in Sec.~\ref{sec:results} and conclude in Sec.~\ref{sec:discussion}.

\section{Preliminaries}\label{sec:prelim}

Consider a foreground galaxy and a background quasar at redshifts $z_g$ and $z_q$, respectively. For an angular separation $\theta_{gq}$, we define the projected separation, or impact parameter, as
\begin{equation}\label{eq:rp}
    r_p \equiv D_A(z_g)\,\theta_{gq} = \frac{\chi(z_g)\,\theta_{gq}}{1+z_g}\,,
\end{equation}
where $D_A$ and $\chi$ are the angular diameter distance and the comoving distance, respectively. We compute distances assuming a flat $\Lambda$CDM cosmology with the \emph{Planck} 2018 parameters~\citep{Planck:2018vyg}. We quote $r_p$ in physical kpc or Mpc and the corresponding comoving separation $(1+z_g)r_p$ in $h^{-1}\,{\rm Mpc}$, where $h$ is the Hubble constant in units of $100\,{\rm km\,s^{-1}\,Mpc^{-1}}$.

A quasar sightline can intersect metal-enriched gas at several redshifts. In order to study the absorption near the redshift of the foreground galaxy, we first consider a single transition $X$ of vacuum rest wavelength $\lambda_X$. The velocity offset of the absorbing gas in the galaxy rest frame is
\begin{equation}\label{eq:dv}
    \Delta v \equiv c\,\frac{z-z_g}{1+z_g}\,,
\end{equation}
where $z$ is the redshift of the absorbing gas and $c$ is the speed of light. The corresponding observed wavelength is
\begin{equation}\label{eq:lam_dv}
    \lambda = \lambda_X(1+z) = \lambda_X\,(1+z_g)\,(1+\Delta v/c)\,.
\end{equation}
For this transition, absorption at $z_g$ appears at $\Delta v=0$.

In this paper, we use the Mg\,II doublet to trace cool ($\sim10^4$\,K) gas around galaxies~\citep{Chen:2010ys,Huang:2021MgII}. We adopt the vacuum rest wavelengths $\lambda_1=2796.3543$ and $\lambda_2=2803.5315$\,\AA~\citep{Pickering:1998MgII}. For the doublet, we use $\Delta v$ as a common velocity coordinate with zero at $\lambda=\lambda_X(1+z_g)$, where $\lambda_X=2798.743$\,\AA~\citep{Perez-Rafols:2014zxa}. Using Eq.~\eqref{eq:lam_dv}, we find that gas at the galaxy redshift produces the two lines at $v_j=c(\lambda_j/\lambda_X-1)$, i.e., $-256$ and $+513$\,km\,s$^{-1}$, respectively.

For each galaxy--quasar pair $i$, we define the transmitted flux at velocity offset $\Delta v$ as
\begin{equation}\label{eq:F}
    F_i(\Delta v) \equiv \frac{f_i(\lambda)}{C_i(\lambda)}\,,
\end{equation}
where $f_i(\lambda)$ is the observed quasar flux at the wavelength given by Eq.~(\ref{eq:lam_dv}). The continuum $C_i(\lambda)$ is the spectrum we would observe in the absence of intervening absorption and includes the emission lines of the quasar.

Using the measured galaxy redshifts in Eq.~(\ref{eq:lam_dv}), we can align the quasar spectra in the galaxy rest frame, which allows us to measure the mean absorption even when the lines are too weak to detect individually. We denote our estimate of $F_i$ by $\widehat F_i$ and average these estimates at fixed $\Delta v$ for each bin of $r_p$ as
\begin{equation}\label{eq:Fbar}
    \widetilde F(\Delta v;r_p) \equiv \frac{\sum_i w_i\,\widehat F_i(\Delta v)}{\sum_i w_i}\,,
\end{equation}
where the sums run over all galaxy--quasar pairs with a flux measurement at $\Delta v$, and $w_i$ depends on the signal-to-noise ratio of the quasar spectrum. In order to correct for residual variations in the continuum, we divide each stack $\widetilde F$ by a linear fit to the flux on either side of the absorption lines. We denote the resulting mean transmitted flux by $\bar F$.

\begin{samepage}We quantify the absorption in the stack by integrating its effective optical depth, $\tau_{\rm eff}=-\ln\bar F$~\citep{Faucher-Giguere:2007peq}, over a velocity interval containing both lines,
\begin{equation}\label{eq:W}
    W_X(r_p) \equiv \frac{\lambda_X}{c}\int_{\rm win} \dd\Delta v\;\tau_{\rm eff}(\Delta v;r_p)\,,
\end{equation}
where $(\lambda_X/c)\,\dd\Delta v$ is an interval of rest-frame wavelength and we set the integration window to be $|\Delta v|<2000$\,km\,s$^{-1}$ for Mg\,II. For weak absorption in the stack, $-\ln\bar F\simeq1-\bar F$, and $W_X$ reduces to the rest-frame equivalent width of the stack (i.e., the integral of the flux deficit $1-\bar F$ over rest-frame wavelength).\par\end{samepage}

Here the weak absorption limit refers to the stack as a whole. The same mean absorption can arise from weak lines along many sightlines or strong lines along relatively few~\citep{Chen:2017Massive}. In the latter case individual lines can be saturated, with nearly all the light absorbed at line center~\citep{Lan:2018oqe}. The mean absorption alone therefore does not determine the mean Mg\,II column density.

The velocity window in Eq.~(\ref{eq:W}) also includes absorption by gas that is uncorrelated with the foreground galaxy. We estimate this contribution by pairing the same background quasars with random points that sample the same survey footprint. These points have redshifts drawn from the galaxy catalog, and we use the assigned values in place of $z_g$ in Eqs.~(\ref{eq:rp})--(\ref{eq:lam_dv}).

The assigned redshift determines which wavelengths in the quasar spectrum fall within the absorption window. We therefore weight the random points to reproduce the redshift distribution of each galaxy sample, and since the random positions are independent of the galaxy density, we use a single reference stack $\bar F^{\rm ran}$ at all projected separations for a given sample.

We apply Eq.~(\ref{eq:W}) separately to the galaxy and random stacks, $\bar F^{\rm gal}$ and $\bar F^{\rm ran}$. The difference gives the mean excess absorption around galaxies,
\begin{equation}\label{eq:Wex}
    \langle W_X\rangle(r_p) \equiv W_X^{\rm gal}(r_p)-W_X^{\rm ran} = -\frac{\lambda_X}{c}\int_{\rm win}\dd\Delta v\,\ln\!\left[\frac{\bar F^{\rm gal}(\Delta v;r_p)}{\bar F^{\rm ran}(\Delta v)}\right]\,.
\end{equation}
Since galaxies cluster, a sightline near a galaxy is more likely to intersect a neighboring halo than a sightline near a random point. The excess can therefore include absorption from gas in both the galaxy's own halo and neighboring halos, as in the Mg\,II analysis of \citet{SDSS-III:2013rno}.

\section{Pipeline}\label{sec:pipeline}

We can now turn to the measurement of the mean excess absorption $\langle W_X\rangle(r_p)$ defined in Sec.~\ref{sec:prelim}. Following earlier studies of Ca\,II and Mg\,II absorption~\citep{Zhu:2013pwa,SDSS-III:2013rno,Lan:2018oqe,Wu:2025DESIMgII,Chen:2025DESIMgII}, we stack the spectra of background quasars in the rest frame of the foreground galaxies. DESI DR1 includes spectroscopic redshifts for approximately $13$ million galaxies and $1.6$ million quasars in the Main Survey alone~\citep{DESI:2025fxa}. Even at projected separations of a few tens of kpc, we have enough galaxy--quasar pairs to study how Mg\,II absorption depends on star formation activity at similar stellar mass and redshift~\citep[see, e.g.,][]{Chen:2010aw,Huang:2021MgII,Chen:2025DESIMgII}. We use the same estimator on Mpc scales, where gas in neighboring halos contributes to the absorption~\citep{SDSS-III:2013rno,Wu:2025DESIMgII}.

\subsection{Estimating the transmitted flux}\label{sec:transmitted_flux}

In this section, we describe how we measure the absorption around the galaxies from the quasar spectra. We first normalize the quasar spectra and average them in the quasar rest frame to construct a template for the continuum. For each galaxy--quasar pair, we then divide the spectrum by this template and correct for the remaining variations in the continuum using the flux on either side of the Mg\,II lines. Finally, we stack the corrected spectra in bins of $r_p$ and calculate $W_X$.

We estimate the transmitted flux using the mean subtraction method of \citet{Perez-Rafols:2014zxa}. We use the galaxy rest frame to align the Mg\,II lines. In the quasar rest frame, the broad emission lines align, while the wavelengths of the Mg\,II lines vary as $(1+z_g)/(1+z_q)$; so we use the mean quasar spectrum in this frame as a template for $C_i$ in Eq.~(\ref{eq:F})~\citep[see also][]{SDSS:2001ros,GontchoAGontcho:2017hru}.

The DESI spectra give the flux and its uncertainty in each wavelength pixel~\citep{DESI:2022nlo}. We average the flux in $1$\,\AA\ bins in the quasar rest frame, weighting each pixel by its overlap with the bin~\citep{SDSS:2001ros}. In order to avoid estimating the mean flux from only a small part of a bin, we impose a minimum wavelength coverage and take this to be half the bin width, counting only pixels with finite flux and finite, positive uncertainty. We use the same overlap weights to average the pixel uncertainties as a measure of the noise in each bin.

We then normalize each spectrum by its mean flux over $2000$--$2600$\,\AA, after requiring the spectrum to span this interval and the mean flux to be positive. We allow for small gaps by requiring measurements in at least $90\%$ of the bins. We calculate the signal-to-noise ratio (SNR), $s$, in these bins from the ratio of the mean flux to the rms of the noise estimates.

In order to construct the template, we average the normalized spectra, including each quasar once. Since quasars differ intrinsically in spectral shape, we allow for a fractional scatter $\sigma_I=0.05$. We weight each spectrum by $w=(s^{-2}+\sigma_I^2)^{-1}$, which limits the contribution of the highest SNR spectra to the mean.

The same quasar can probe the gas around several galaxies at different redshifts. In order to stack the spectra at fixed $\Delta v$, we adopt a common velocity grid with bins of width $50$\,km\,s$^{-1}$ as in Ref.~\citep{Perez-Rafols:2014zxa}. For each galaxy--quasar pair $i$, we use the galaxy redshift in Eq.~(\ref{eq:lam_dv}) to determine the observed wavelength interval corresponding to each bin.
We average the quasar flux over this interval and the template over the corresponding interval in the quasar rest frame. As for the $1$\,\AA\ bins, we require valid pixels to cover at least half the width of each interval. Dividing the flux and its noise estimate by the normalization and the template gives an initial estimate of the transmission $F_i^{(0)}(\Delta v)$, and a corresponding noise estimate $E$.

After division by the template, the continuum near the doublet can lie above or below unity and vary with wavelength~\citep[see, e.g.,][]{eBOSS:2019mbs,DESI:2024ewh}. We estimate the level and slope from $F_i^{(0)}$ in two intervals, or sidebands, at $2000<|\Delta v|<5000$\,km\,s$^{-1}$, and constrain the continuum on both sides of the doublet by requiring a finite flux ratio and a finite, positive $E$ in at least $30$ of the $60$ bins in each sideband.

In averaging $F_i^{(0)}$ within each sideband, we give less weight to the noisier bins. Since using each bin's flux to estimate its SNR would favor upward noise fluctuations, we use the weighted mean flux ratio $m$ in that sideband as the signal, giving each bin a weight $\sigma^{-2}=[(E/m)^2+\sigma_I^2]^{-1}$. The weights depend on $m$, so we calculate $m$ iteratively, starting with the arithmetic mean. The sideband means and the corresponding weighted mean velocities define a straight line $L_i(\Delta v)$~\citep[see also][]{GontchoAGontcho:2017hru}.

In order to reduce the effect of unrelated absorption lines and bad pixels, we also exclude sideband bins that differ from $L_i$ by more than $3\sigma$. Using the remaining bins, we recompute the weighted mean flux ratio and velocity in each sideband and update $L_i$ once. We discard the pair if more than $20\%$ of the measured bins on either side are excluded or if either new mean is nonpositive. We avoid dividing by a noisy estimate of the continuum, and instead subtract the fitted departure from unity,
\begin{equation}\label{eq:local_corr}
    \widehat F_i(\Delta v) = F_i^{(0)}(\Delta v) + 1 - L_i(\Delta v)\,.
\end{equation}

We stack the corrected spectra in one bin of $r_p$ at $10$--$25$\,kpc and $14$ bins of width $0.2$\,dex from $25$\,kpc to about $16$\,Mpc. At each $\Delta v$, we average the spectra in a given radial bin using the same quasar weights $w_i$ as for the template [Eq.~(\ref{eq:Fbar})]. We keep the values with $-2\leq\widehat F_i\leq3$, which excludes extreme fluctuations while allowing for negative fluxes due to noise.

The continuum of the stack can still differ slightly from unity; for example, an unrelated line excluded by the $3\sigma$ cut can contribute to the stack if it passes the flux cut. We therefore fit a linear continuum to the stack itself~\citep[see also][]{Perez-Rafols:2014zxa,Rubin:2018PRIMUS,Gu:2026dbj}, where we take the unweighted mean flux in each sideband and divide $\widetilde F$ by the line joining these means at the sideband centers. Doing this gives $\bar F$ and removes most of any absorption that is nearly constant across the window and both sidebands. We then integrate $-\ln\bar F$ over the window [Eq.~(\ref{eq:W})] to obtain $W_X$ without fitting the absorption lines.

Note that there is some freedom in the choice of the coverage cuts above. We have checked that requiring $25\%$ or $75\%$ coverage in place of $50\%$ for both individual bins and sidebands changes $W_X^{\rm gal}$ by less than $0.5\%$ in each radial bin at $25$--$100$\,kpc.

\subsection{Measuring the excess absorption}\label{sec:excess_absorption}

In order to isolate the absorption correlated with the foreground galaxies, we subtract the absorption measured around random points [Eq.~(\ref{eq:Wex})]. We use the same background quasar sample for both measurements. This subtraction can also reduce the effect of errors in the continuum fit, as in earlier Mg\,II studies using randomized pairs~\citep{SDSS-III:2013rno,Wu:2025DESIMgII}.

We note that the redshift distribution of the random points matters in our analysis. For example, consider the Galactic Ca\,II line at $3935$\,\AA~\citep{Murga:2015CaII}. This line falls in the Mg\,II window at $z_g=0.41$, but in the blue sideband at $z_g=0.42$, so it can increase the inferred absorption in the first case and lower the fitted continuum in the second. If the redshift distributions differ, the line can fall in the absorption window more often in one stack than in the other. We therefore match the redshift distribution of the random points to that of each galaxy sample.

The Galactic Ca\,II absorption also varies across the sky~\citep{Murga:2015CaII}. Although we use the same quasar sample, the number of pairs each quasar contributes depends on how many galaxies or random points lie nearby. Even at fixed $z_g$, Galactic absorption need not cancel if a given region contributes a larger share of the pairs to one stack than to the other.

The random points sample the survey area uniformly~\citep{Ross:2024nlf,DESI:2024aax}. DESI, however, obtains spectra for a larger fraction of the galaxies in regions covered by several telescope pointings~\citep{DESI:2024aax}. If no fiber is available for a galaxy in one pointing, DESI can still observe it in another.

In order to match the survey coverage, we group galaxies and random points by the number of DESI pointings in which a working fiber could reach their position~\citep{DESI:2024aax}. Before pairing with quasars, we count galaxies ($N_{\rm gal}$) and random points ($N_{\rm ran}$) in bins of width $\Delta z=0.01$ within each group. We weight each random point by $N_{\rm gal}/N_{\rm ran}$ so that the total weight in each bin equals the galaxy count. In the random stack, this factor multiplies $w_i$ in both sums of Eq.~(\ref{eq:Fbar}).

Since we expect $W_X^{\rm ran}$ to be independent of $r_p$, we estimate it at large separations where pairs are more numerous. We combine the random pairs in the six outer bins (\mbox{$1$--$16$\,Mpc}), summing the numerator and denominator of Eq.~(\ref{eq:Fbar}) separately at each velocity, and subtract the resulting $W_X^{\rm ran}$ from each bin of the galaxy profile.

\subsection{Estimation of the covariance matrix}\label{sec:covariance}

We next estimate the statistical error on the mean excess absorption in each bin of $r_p$ and the covariance between bins. The measurements are correlated in part because we subtract the same $W_X^{\rm ran}$ at all separations. A given quasar spectrum can also contribute to several bins when paired with different galaxies~\citep{eBOSS:2019mbs}.

Nearby sightlines can probe the same large-scale structures. We therefore resample regions of the sky using a spatial jackknife~\citep[see, e.g.,][]{SDSS:2001fzq,Lundgren:2009rr,Gauthier:2009nj}. We divide the quasar sightlines into $256$ regions, with $170$ in the northern Galactic cap and $86$ in the southern cap. We set the boundaries so that the quasar weights $w_i$ sum to nearly the same total in each region, counting each quasar once. We omit one region at a time, excluding all pairs whose quasar lies in that region. Each time we recompute both the galaxy and random stacks. Since the foreground counts are unchanged, we keep the weights $N_{\rm gal}/N_{\rm ran}$ fixed.

For a profile with $N_{\rm d}$ bins, let $d_a=\langle W_X\rangle(r_{p,a})$ denote the measurement in bin $a$. Omitting the quasars in region $k$ gives a new profile, or jackknife realization, with values $d_a^{(k)}$. We keep the $N_{\rm JK}$ realizations with measurements in all $N_{\rm d}$ bins. We estimate the covariance between bins $a$ and $b$ from the scatter among these profiles~\citep{Bouche:2006ec,Norberg:2008tg,Gauthier:2009nj},
\begin{equation}\label{eq:jk_cov}
    \mathcal{C}_{ab} = \frac{N_{\rm JK}-1}{N_{\rm JK}}
    \sum_{k=1}^{N_{\rm JK}} \left(d_a^{(k)}-\bar d_a\right)\left(d_b^{(k)}-\bar d_b\right)\,,
\end{equation}
where $\bar d_a$ is the mean of $d_a^{(k)}$ over these realizations. We quote $\sqrt{\mathcal C_{aa}}$ as the statistical error in bin $a$ and use the full covariance matrix to determine the significance of the profile. In order to estimate the uncertainty in the difference between two profiles, we omit the same region from both samples and apply Eq.~(\ref{eq:jk_cov}) to the resulting set of differences.

\section{Data}\label{sec:data}

\begin{figure}[!b]
\centering
\includegraphics{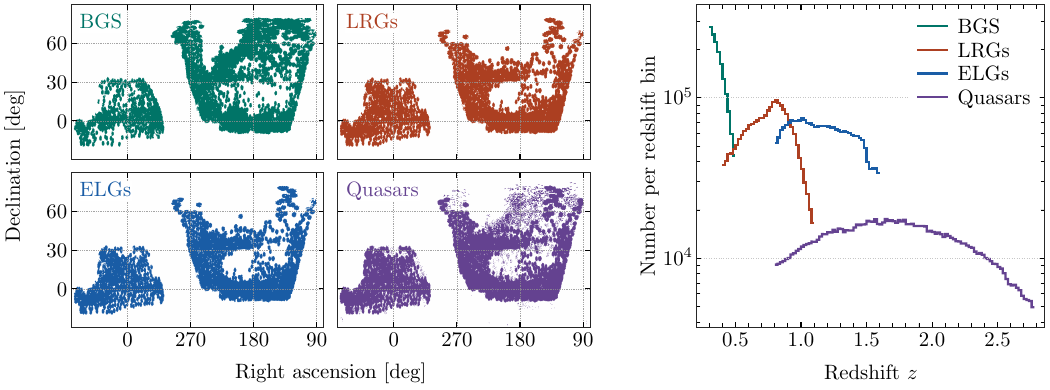}
\caption{Sky coverage and redshift distributions of our DESI DR1 samples before pairing. Each colored HEALPix~\citep{Gorski:2004by} pixel ($N_{\rm side}=128$) contains at least one object. The histograms show the number of objects in bins of width $\Delta z=0.02$.}
\label{fig:desi_samples}
\end{figure}

From DESI DR1~\citep{DESI:2025fxa}, we use galaxy redshifts and quasar spectra covering $3600$--$9824$\,\AA\ with a resolving power $R=\lambda/\Delta\lambda$ ranging from about $2000$ at the blue end to $5200$ at the red end~\citep{DESI:2022xcl,DESI:2022nlo,DESI:2025fxa}. DESI determines redshifts and spectral types by fitting templates to the spectra with \textsc{Redrock}~\citep{DESI:2025fxa}. Figure~\ref{fig:desi_samples} shows the sky coverage and redshift distributions of our galaxies and quasars.

\subsection{Foreground galaxies}\label{sec:foreground_galaxies}

We take galaxy positions and spectroscopic redshifts from the DESI DR1 large-scale structure catalogs~\citep{Ross:2024nlf,DESI:2024aax}. At low redshifts, we use both the magnitude-limited bright sample and the fainter, color-selected sample of the Bright Galaxy Survey (BGS)~\citep{Hahn:2022dnf}. At higher redshifts, we use luminous red galaxies (LRGs) and emission-line galaxies (ELGs). The LRG selection favors massive, passively evolving galaxies~\citep{DESI:2022gle}, while the ELG selection favors star-forming galaxies with strong [O\,II] emission~\citep{Raichoor:2022jab}. As in the DESI DR1 clustering analysis, we use the higher-priority ELG sample (\texttt{ELG\_LOP}) and exclude galaxies also targeted as quasars~\citep{DESI:2024aax}. Table~\ref{tab:galaxy_samples} summarizes the three samples. We take stellar masses $M_\star$ from the DESI DR1 \textsc{FastSpecFit} catalog (v2.1)~\citep{Moustakas:2023FastSpecFit,Moustakas:2026gzf,DESI:2025fxa}.

\begin{table}[!htbp]
\centering
\setlength{\tabcolsep}{3pt}
\begin{tabular*}{\linewidth}{@{\extracolsep{\fill}}llcccr@{}}
\toprule
Sample & Catalog & Redshift range & Median $z_g$ & $\log_{10}(M_\star/M_\odot)$ & Galaxies \\
\midrule
BGS & \texttt{BGS\_ANY} & $0.30 < z_g < 0.50$ & $0.36$ & $11.15$ $(10.77$--$11.49)$ & $1{,}522{,}736$ \\
LRGs & \texttt{LRG} & $0.40 < z_g < 1.10$ & $0.75$ & $11.48$ $(11.33$--$11.69)$ & $2{,}138{,}627$ \\
ELGs & \texttt{ELG\_LOPnotqso} & $0.80 < z_g < 1.60$ & $1.16$ & $9.73$ $(9.18$--$10.46)$ & $2{,}432{,}072$ \\
\bottomrule
\end{tabular*}
\caption{Galaxy samples before pairing. We give the median $\log_{10}(M_\star/M_\odot)$ and, in parentheses, the 16th and 84th percentiles for galaxies with stellar mass estimates ($h=0.6766$).}
\label{tab:galaxy_samples}
\end{table}

\subsection{Background quasars and pair selection}\label{sec:background_quasars}

For the background spectra, we select Main Survey objects classified as quasars by \textsc{Redrock}, with unflagged redshifts and fibers (\texttt{ZWARN}$=0$ and \texttt{COADD\_FIBERSTATUS}$=0$). We retrieve the primary coadded spectra through SPARCL~\citep{Juneau:2024SPARCL} and match them by DESI target identifier, requiring agreement in spectral type and redshift. This gives $1{,}553{,}530$ quasars.

In order to normalize each spectrum, we need the rest-frame interval $2000$--$2600$\,\AA\ to fall within the DESI wavelength range, which restricts the sample to $0.8\lesssim z_q\lesssim2.78$. In all, $1{,}267{,}379$ quasars pass the normalization cuts of Sec.~\ref{sec:transmitted_flux}. For each galaxy--quasar pair, we also require the spectrum to cover the Mg\,II doublet and the two sidebands used to fit the continuum. Requiring this full interval to lie redward of $3600$\,\AA\ sets an instrumental lower limit of $z_g\simeq0.31$.

In the quasar rest frame, the window is centered at $\lambda_X(1+z_g)/(1+z_q)$ [Eq.~(\ref{eq:lam_dv})]. When $z_q$ is close to $z_g$, gas flowing out of the quasar can absorb at the same wavelength. We therefore require a minimum velocity separation of $0.04c$ ($\simeq12{,}000$\,km\,s$^{-1}$)~\citep{Perez-Rafols:2014zxa,Harvey:2026dic}, using the relativistic Doppler relation to obtain the minimum $z_q$.

At fixed $z_g$, the Mg\,II doublet moves to shorter wavelengths in the quasar rest frame as $z_q$ increases. Blueward of quasar Ly$\alpha$ emission, the Mg\,II lines can blend with absorption by intervening hydrogen in the Ly$\alpha$ forest~\citep{Napolitano:2023mly,Wu:2025DESIMgII}. We avoid this contamination by requiring the window and both sidebands to lie at least $3000$\,km\,s$^{-1}$ redward of quasar Ly$\alpha$ emission~\citep[see also][]{Nestor:2004dz}. The lower limit on $z_g$ imposed by this cut increases with $z_q$. At $z_q=2.5$, for example, only galaxies at $z_g\gtrsim0.56$ contribute.

\subsection{Random catalogs}\label{sec:random_catalogs}

For each foreground sample, we use the corresponding DESI random catalogs to estimate $W_X^{\rm ran}$. The random points sample the survey footprint, with redshifts drawn from galaxies in the same imaging region~\citep{Ross:2024nlf,DESI:2024aax}. We pair these points with quasars using the same selection criteria as for the galaxies, with the assigned redshift in place of $z_g$.

For the random stack, we use one of these catalogs for BGS, four for LRGs and one for ELGs, which gives $5.2$, $57.4$ and $14.8$ million random points, respectively, in the redshift ranges of Table~\ref{tab:galaxy_samples}. As we described in Sec.~\ref{sec:excess_absorption}, we match the counts in redshift and coverage, separately for each sample and subsample. We group together positions covered by four or more pointings for BGS and five or more for LRGs and ELGs.

\subsection{Stellar populations of BGS galaxies}\label{sec:galaxy_properties}

For BGS, we can also use the spectra of the foreground galaxies to study how Mg\,II absorption depends on recent star formation. These spectra cover H$\alpha$ over most of the BGS redshift range. In star-forming regions, H$\alpha$ emission arises from gas ionized by short-lived massive stars and thus traces recent star formation~\citep{Kennicutt:2012ea,Chen:2010aw,Huang:2021MgII}. We take the rest-frame equivalent width (EW) of the narrow H$\alpha$ line from \textsc{FastSpecFit}~\citep{Moustakas:2023FastSpecFit,Moustakas:2026gzf}. The EW measures the line strength relative to the continuum within the DESI fiber.

In order to compare stronger and weaker H$\alpha$ emitters of similar stellar mass and redshift, we start with the parent \texttt{BGS\_ANY} catalog. We divide the galaxies with \textsc{FastSpecFit} measurements into $12$ equal-number redshift bins and each of these into $20$ equal-number stellar mass bins, and within each bin, we separate galaxies below the median H$\alpha$ EW from those at or above it. We then apply the redshift cut $0.30<z_g<0.50$ of Table~\ref{tab:galaxy_samples} to both samples. We impose no H$\alpha$ detection cut, so our samples include the catalog entries with zero EW, both nondetections and galaxies with no usable pixels at H$\alpha$.

The break in the galaxy continuum at $4000$\,\AA\ provides a second way to compare the stellar populations of the two H$\alpha$ samples. Absorption by numerous metal lines in stellar atmospheres reduces the flux blueward of the break. In hotter stars, the metals are more highly ionized and the absorption is weaker~\citep{SDSS:2002vxr}. At similar metallicity, a weaker break thus indicates a larger contribution of young stars to the optical light~\citep{SDSS:2002vxr,Huang:2016LRG}.

We use the narrow definition of the break strength~\citep{Balogh:1999xv}. The index $D_n(4000)$ is the ratio of the mean flux density per unit frequency in the rest-frame interval $4000$--$4100$\,\AA\ to that in $3850$--$3950$\,\AA. We take this ratio from \textsc{FastSpecFit}, which measures it after subtracting the emission lines~\citep{Moustakas:2023FastSpecFit,Moustakas:2026gzf}, and divide the parent BGS sample with measured $D_n(4000)$ into $10$ redshift bins and $10$ stellar mass bins per redshift bin, again with equal numbers. We split each bin at the median $D_n(4000)$, keeping the original H$\alpha$ selections.

\subsection{Individually detected Mg~II absorbers}\label{sec:mgii_catalog}

We use the DESI DR1 Mg\,II absorber catalog~\citep{Napolitano:2023mly,DESI:2025fxa} to assess how much individually detected systems contribute to the BGS stacks. For each system, the catalog gives the absorber redshift and the rest-frame equivalent width $W_{2796}$ of the stronger line of the doublet. We select systems with $W_{2796}$ between $0.3$ and $5$\,\AA. For each galaxy--quasar pair, we search the catalog for absorbers on the same sightline within $1000$\,km\,s$^{-1}$ of the galaxy, adopting the velocity interval of earlier Mg\,II searches~\citep{Chen:2010ys,Huang:2021MgII}.

\section{Modeling the Mg~II absorption profile}\label{sec:profile_model}

We now model the mean excess Mg\,II absorption measured over the full redshift range of each galaxy sample. Since galaxies cluster, even a sightline passing close to a galaxy can intersect gas in a neighboring halo. Previous studies have modeled the inferred gas surface density as a sum of one-halo and two-halo terms~\citep{SDSS-III:2013rno,Wu:2025DESIMgII}, and we apply this decomposition directly to the mean excess absorption,
\begin{equation}\label{eq:mgii_halos}
    \langle W_{\rm Mg\,II}\rangle_{\rm model}(r_p)
    = \underbrace{A_1\,u_1(r_p;r_s)}_{\rm one\ halo}
    + \underbrace{A_2\,u_2(r_p)}_{\rm two\ halos}\,.
\end{equation}
We normalize $u_1$ and $u_2$ so that $A_1$ and $A_2$ give the average of each term over the area at $25$--$100$\,kpc and $1$--$16$\,Mpc, respectively. For $u_1$, we project a Navarro--Frenk--White (NFW) profile~\citep{Navarro:1996gj,SDSS-III:2013rno} along the line of sight,
\begin{equation}\label{eq:mgii_one}
    u_1(r_p;r_s)\propto\int_{-\infty}^{\infty}
    \frac{\dd\ell}{(r/r_s)(1+r/r_s)^2}\,,\qquad r=\sqrt{r_p^2+\ell^2}\,,
\end{equation}
where $\ell$ is the physical line-of-sight separation and $r_s$ is the scale radius of the mean one-halo absorption profile. The mean can decline with $r_p$ if the fraction of sightlines with Mg\,II absorption decreases, even if individual absorbers are equally strong~\citep{Huang:2016LRG,Chen:2017Massive}. Note that we do not assume that $r_s$ coincides with the scale radius of the dark matter halo.

\subsection{The two-halo term}\label{sec:transmission_correlation}

Recall that we measure the excess absorption from the ratio of the galaxy and random stacks [Eq.~(\ref{eq:Wex})]. In order to calculate $u_2$, it is useful to express this ratio in terms of the galaxy--transmission cross-correlation~\citep{eBOSS:2019mbs}. Consider first a single line at fixed redshift and assume for simplicity that we know the quasar continua. Let $\delta_g=n_g/\langle n_g\rangle-1$ and $\delta_F=F/\langle F\rangle-1$ denote fractional fluctuations in galaxy number density and transmission. The random points sample the mean transmission, $\langle F\rangle_{\rm ran}=\langle F\rangle$. In the average around galaxies, each volume element contributes in proportion to the number of galaxies it contains. At comoving separation $\boldsymbol s$, we therefore have
\[
    \frac{\langle F\rangle_{\rm gal}(\boldsymbol s)}{\langle F\rangle_{\rm ran}}-1
    =\frac{\langle n_g(\boldsymbol x)\,\delta_F(\boldsymbol x+\boldsymbol s)\rangle}{\langle n_g\rangle}
    =\langle\delta_g(\boldsymbol x)\,\delta_F(\boldsymbol x+\boldsymbol s)\rangle
    \equiv\xi^s_{gF}(\boldsymbol s)\,,
\]
where we used $n_g/\langle n_g\rangle=1+\delta_g$ and $\langle\delta_F\rangle=0$. The superscript $s$ denotes redshift space, since peculiar velocities shift the observed wavelength of the line.

We model the contribution of neighboring halos to $\xi^s_{gF}$ in linear theory~\citep{Kaiser:1987qv,eBOSS:2019mbs},
\begin{equation}\label{eq:pgx}
    \xi^s_{\rm lin}(\boldsymbol s)=\int\frac{\dd^3k}{(2\pi)^3}\,e^{i\boldsymbol k\cdot\boldsymbol s}P^s_{gF}(k,\mu)\,,
    \qquad P^s_{gF}=b_g b_F(1+\beta_g\mu^2)(1+\beta_F\mu^2)P_m(k)\,,
\end{equation}
where $P^s_{gF}$ is the galaxy--transmission cross-power spectrum, $P_m$ the linear matter power spectrum from \texttt{CAMB}~\citep{Lewis:1999bs}, and $\mu$ the cosine of the angle between $\boldsymbol k$ and the line of sight. The biases $b_g$ and $b_F$ describe the response of the galaxy density and transmission to a matter overdensity. We use $\beta_g=f/b_g$, where $f$ is the logarithmic growth rate, and fix $\beta_F=0.5$ as for metals in the DESI Ly$\alpha$ forest analysis~\citep{DESI:2024ewh}.

At a given observed wavelength, the two lines of the Mg\,II doublet correspond to different absorber redshifts~\citep{eBOSS:2019mbs}. The transverse separation $s_\perp=(1+z_g)r_p$ is the same for both lines. Along the line of sight, we evaluate $\xi^s_{\rm lin}$ at $s_{\parallel,j}\simeq(1+z_g)(\Delta v-v_j)/H(z_g)$, where $v_j$ is the velocity offset of line $j$ and $H$ is the expansion rate. We give the lines equal weight and absorb the overall normalization into $b_F$. For neighboring halos alone, our model for the transmission ratio before continuum fitting is then
\begin{equation}\label{eq:mgii_doublet}
    \left.\frac{\langle F\rangle_{\rm gal}}{\langle F\rangle_{\rm ran}}\right|_{\rm two\ halos}
    =1+\underbrace{\tfrac12\left[\xi^s_{\rm lin}(s_\perp,s_{\parallel,1})+\xi^s_{\rm lin}(s_\perp,s_{\parallel,2})\right]}_{\xi_2(r_p,\Delta v)}\,.
\end{equation}

For $|\xi_2|\ll1$, the corresponding excess effective optical depth is $-\ln(1+\xi_2)\simeq-\xi_2$. We approximate the effect of continuum fitting to first order by subtracting the line through the two sideband means of $\xi_2$. The slope integrates to zero over the symmetric velocity window, giving
\begin{equation}\label{eq:mgii_two}
    u_2(r_p)\propto -\frac{\lambda_X}{c}\int_{\rm win}\dd\Delta v\,
    \left[\xi_2(r_p,\Delta v)-\bar\xi_{2,\rm side}(r_p)\right]\,,
\end{equation}
where $\bar\xi_{2,\rm side}$ is the mean of $\xi_2$ over both sidebands. In extrapolating this model to small $r_p$, we neglect that the distinct halos cannot overlap, which reduces the number of close pairs~\citep[see, e.g.,][]{Zu:2021zcg}.

\subsection{Fitting the profiles}\label{sec:profile_fit}

Normalizing $u_2$ removes the overall factor $b_g b_F$, but its shape still depends on $b_g$ through $\beta_g$. We estimate $b_g$ from the projected galaxy autocorrelation~\citep{Davis:1982gc} at comoving separations of $5$--$40\,h^{-1}$\,Mpc using the \citet{LandySzalay} estimator and integrating to $40\,h^{-1}$\,Mpc along the line of sight~\citep{SDSS:2001fzq}. For this fit, we project $b_g^2(1+\beta_g\mu^2)^2P_m^{\rm NL}(k)$, where $P_m^{\rm NL}$ is the nonlinear matter power spectrum from \texttt{HALOFIT}~\citep{Takahashi:2012em}.

\begin{figure}[!t]
\centering
\includegraphics[trim=0 8bp 0 4bp,clip]{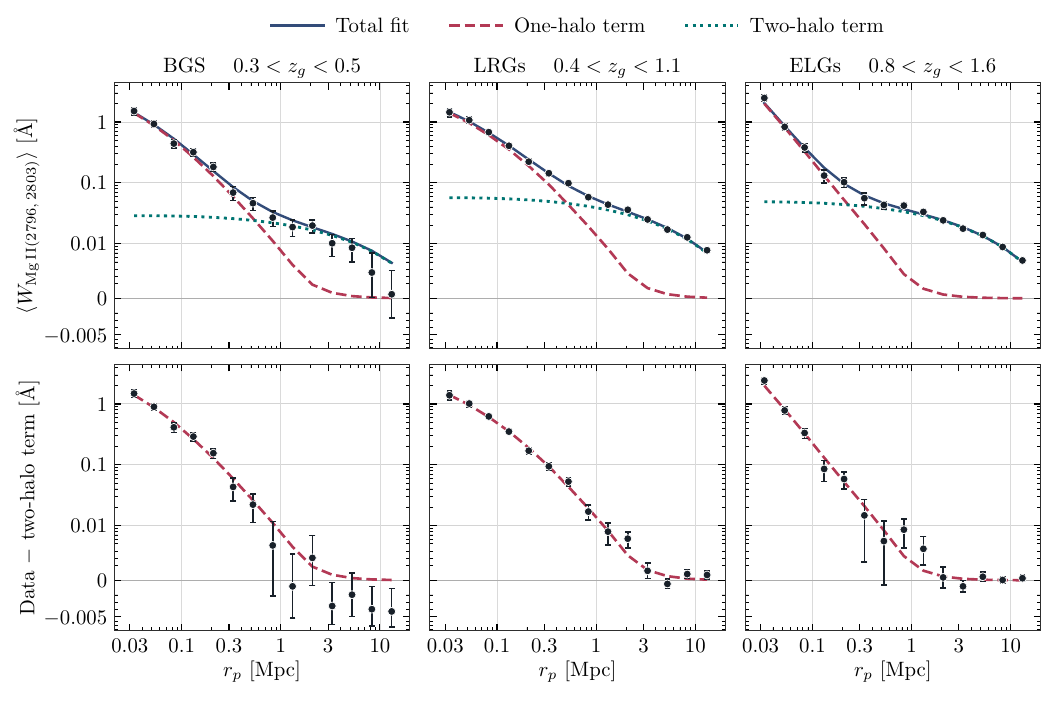}
\caption{Mean excess absorption in the Mg\,II $\lambda\lambda2796,2803$ doublet at the weighted mean separation in each bin. We integrate the effective optical depth over both lines and subtract the same integral around random points. The points show the measurements before (top) and after (bottom) subtracting the fitted two-halo term. The dashed curves show the same one-halo term in both rows. For the $1\sigma$ errors in the lower panels, we repeat the fit and subtraction in each jackknife realization. The vertical scale is linear within $0.005$\,\AA\ of zero and logarithmic elsewhere.}
\label{fig:mean_profiles}
\end{figure}

We allow $b_g$ to vary across the broad redshift ranges of the LRG and ELG samples and fit $b_g$ separately in three bins for LRGs ($0.4$--$0.6$, $0.6$--$0.8$, $0.8$--$1.1$) and ELGs ($0.8$--$1.0$, $1.0$--$1.2$, $1.2$--$1.6$). We average the values in these bins, weighting by the number of galaxies, and find the effective biases to be $b_g=1.42$, $2.15$ and $1.37$ for BGS, LRGs and ELGs, respectively. We evaluate $u_2$ at the weighted mean redshifts of these samples ($0.37$, $0.71$ and $1.12$).

We omit the $10$--$25$\,kpc bin from the fits because light from the foreground galaxy can enter the quasar fiber at small angular separations~\citep{Lopez:2011pz,Guha:2026kti}. We fit both terms jointly to the remaining $N_{\rm d}=14$ bins, averaging the model over each annulus by area, and minimize $\chi^2$ for $A_i\geq0$ and $1\leq r_s/{\rm kpc}\leq2000$ using $\Psi=[(N_{\rm JK}-N_{\rm d}-2)/(N_{\rm JK}-1)]\mathcal C^{-1}$ as an approximately bias-corrected inverse covariance~\citep{Hartlap:2006kj,Friedrich:2015nga}.

We use the profile likelihood method to estimate the uncertainties in $A_1$ and $A_2$. For each trial value of one amplitude, we refit the other amplitude and $r_s$, and the lower and upper $1\sigma$ limits correspond to $\Delta\chi^2=1$ relative to the best fit. For each term, we quote $\mathrm{SNR}=A_i/\sigma_i$, where $\sigma_i$ is the mean of the lower and upper errors.

We also estimate the SNR of the full profile without fitting a halo model. In order to compare the measurements in all $N_{\rm d}$ bins with zero excess absorption, we compute $\chi^2_0=\sum_{ab}d_a\Psi_{ab}d_b$. If the covariance were known exactly, noise alone would contribute $N_{\rm d}$ to $\chi^2_0$ on average. We subtract this contribution to estimate $\mathrm{SNR}=\sqrt{\chi^2_0-N_{\rm d}}$~\citep{DES:2021qnp}. Note that this subtraction is approximate for our jackknife covariance.

\section{Results}\label{sec:results}

In this section, we present the results of our analysis. We begin with an itemized summary of results below, and the following sections go into detail on our findings. 

\subsection{Summary of results}

\begin{itemize}\setlength{\itemsep}{2pt}\setlength{\parsep}{0pt}\setlength{\parskip}{0pt}
\item We measure the one-halo contribution to Mg\,II absorption with SNR of $13.7$, $15.3$ and $12.5$ for BGS, LRGs and ELGs, respectively. For the two-halo term, we find SNR of $21.0$ for LRGs and $32.3$ for ELGs, and 5.3 for BGS.

\item When we restrict LRGs and ELGs to similar mean redshifts, our measurements agree within the uncertainties at $25$--$40$\,kpc. At $100$--$158$\,kpc, we find $0.41\pm0.09$\,\AA\ more absorption around LRGs.

\item Among BGS galaxies of similar stellar mass and redshift, we find about twice as much Mg\,II absorption around the stronger H$\alpha$ emitters at $25$--$100$\,kpc. We find no comparable enhancement at $100$--$398$\,kpc.

\end{itemize}

\subsection{Mean Mg~II absorption profiles}\label{sec:mean_profiles}

Figure~\ref{fig:mean_profiles} shows the mean excess Mg\,II absorption around BGS galaxies, LRGs and ELGs. Fitting Eq.~(\ref{eq:mgii_halos}) to each profile, we measure the one-halo term with SNR ranging from $12.5$ to $15.3$ (Table~\ref{tab:mgii_components}). The one-halo term dominates at small separations. By $1.3$\,Mpc, the two-halo term (neighboring halos) dominates, accounting for $35.7$ of the $44.0$\,m\AA\ predicted by the LRG fit. For the two-halo term, we find SNR of $21.0$ and $32.3$ for LRGs and ELGs, respectively, and $5.3$ for BGS galaxies. We find $r_s=62$\,kpc for BGS and $107$\,kpc for LRGs. The ELG fit reaches the lower limit of $1$\,kpc, leaving $r_s$ unresolved.

\begin{table}[!htbp]
\centering
\renewcommand{\arraystretch}{1.08}
\begin{tabular*}{\linewidth}{@{\extracolsep{\fill}}lccccc@{}}
\hline\hline
 & \multicolumn{2}{c}{One halo, $25$--$100$\,kpc} & \multicolumn{2}{c}{Two halos, $1$--$16$\,Mpc} & Full profile \\
Sample & $A_1$ [\AA] & $A_1/\sigma_1$ & $A_2$ [m\AA] & $A_2/\sigma_2$ & SNR \\
\hline
BGS  & $0.689\pm0.050$ & $13.7$ & $6.62\pm1.24$ & $5.3$ & $15.7$ \\
LRGs & $0.779\pm0.051$ & $15.3$ & $10.33\pm0.49$ & $21.0$ & $37.9$ \\
ELGs & $0.620\pm0.049$ & $12.5$ & $7.63\pm0.24$ & $32.3$ & $35.0$ \\
\hline\hline
\end{tabular*}
\caption{Amplitudes of the one- and two-halo terms from our joint fit to the Mg\,II absorption in all $14$ bins. The last column gives the SNR of the measured profile before fitting. The fits give $\chi^2=10.6$, $9.5$ and $10.6$ for BGS, LRGs and ELGs, respectively ($11$ degrees of freedom).}
\label{tab:mgii_components}
\end{table}

In order to test how much the amplitudes depend on the assumed profile, we replace the projected NFW profile by a power law with a free slope, which increases $A_1$ by $0.03$\,\AA\ for LRGs and changes it by less than $0.02$\,\AA\ for BGS galaxies and ELGs. The power law assigns more absorption to the one-halo term at large separations for LRGs and BGS galaxies, leading to lower SNR values of $10.9$ and $3.4$ for $A_2$, respectively. The amplitudes are much less sensitive to $b_g$, and both LRG amplitudes change by less than $0.2\%$ when we fit the autocorrelation only at separations above $8\,h^{-1}$\,Mpc, which lowers $b_g$ to $2.12$.

\begin{figure}[!t]
\centering
\includegraphics{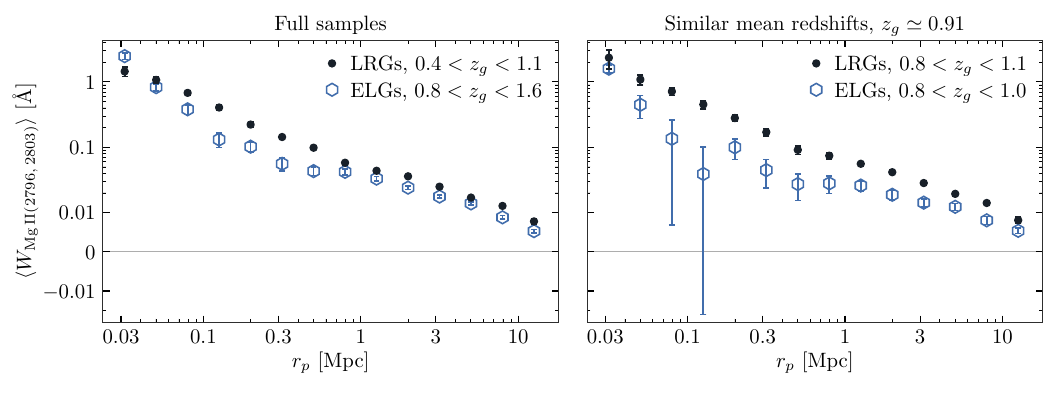}
\caption{Mean excess Mg\,II absorption around LRGs and ELGs in the full samples (left) and at similar mean redshifts (right). We show the measurements at geometric bin centers with $1\sigma$ jackknife uncertainties. The vertical scale is linear within $0.01$\,\AA\ of zero and logarithmic elsewhere.}
\label{fig:halo_profiles}
\end{figure}

\subsection{Mg~II absorption around LRGs and ELGs}

We now compare the Mg\,II profiles of LRGs and ELGs (Fig.~\ref{fig:halo_profiles}). In the full samples, we find stronger absorption around ELGs than around LRGs at $25$--$40$\,kpc, with $2.48\pm0.29$ and $1.45\pm0.23$\,\AA, respectively. We find the order to be reversed at $100$--$158$\,kpc, with $0.27\pm0.05$\,\AA~more absorption around the LRGs compared to ELGs. \citet{Lan:2018oqe} also found stronger Mg\,II absorption around ELGs than around LRGs at separations below $100$\,kpc using SDSS spectra. In the DESI Early Data Release, Z.~\citet{Chen:2025DESIMgII} found a similar reversal, where, compared with their most massive ELGs, LRGs showed weaker absorption below $70$\,kpc and stronger absorption beyond $100$\,kpc.

Our LRG and ELG samples span different redshift ranges (Fig.~\ref{fig:desi_samples}). After correcting for incompleteness, \citet{Chang:2025fnu} found that at fixed stellar mass and projected separation, Mg\,II absorbers are more common around quiescent LRGs at higher redshift. In order to compare the profiles at similar mean redshifts, we restrict the ELGs to $0.8<z_g<1.0$ and the LRGs to $0.8<z_g<1.1$. The absorption around ELGs and LRGs then agrees within the uncertainties at $25$--$40$\,kpc, where we measure $1.59\pm0.23$ and $2.34\pm0.76$\,\AA, respectively. Most of the uncertainty in the LRG measurement is due to one of the $170$ LRG--quasar pairs in this bin, and we find $1.64\pm0.26$\,\AA\ when we omit this pair. The mean absorption decreases more slowly with projected separation around LRGs than around ELGs, and we find $0.41\pm0.09$\,\AA~more absorption around LRGs compared to ELGs at $100$--$158$\,kpc.

In these redshift intervals, the median $\log_{10}(M_\star/M_\odot)$ is $11.47$ for LRGs and $9.59$ for ELGs. Since the two populations also differ in their star formation activity~\citep{Chen:2025DESIMgII}, we cannot tell from this comparison alone how Mg\,II absorption varies with star formation at fixed stellar mass. We therefore turn to the BGS sample in the next section.

\subsection{Mg~II absorption and H\texorpdfstring{$\alpha$}{alpha} emission}\label{sec:bgs_halpha}

\begin{figure}[!t]
\centering
\includegraphics{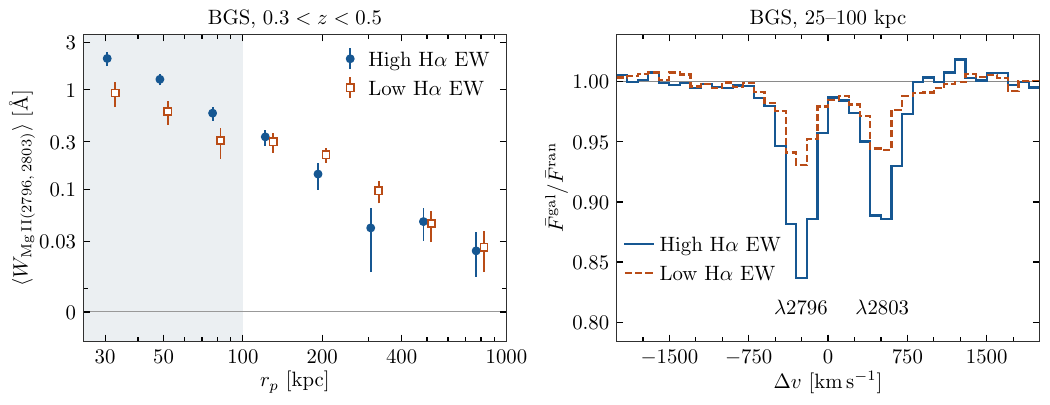}
\caption{Mean excess Mg\,II absorption around BGS galaxies with stronger and weaker H$\alpha$ emission. Left, radial profiles with $1\sigma$ jackknife uncertainties (linear scale below $0.03$\,\AA). Right, ratio of mean transmission around galaxies to that around random points for the $4398$ and $4395$ pairs in the shaded interval, respectively. We combine adjacent velocity bins for display.}
\label{fig:bgs_halpha}
\end{figure}

We use the BGS sample to compare galaxies with different H$\alpha$ EWs at similar stellar mass and redshift. Weighting the pairs at $25$--$100$\,kpc as in the stacks, we find a median $\log_{10}(M_\star/M_\odot)$ of $11.18$ for the stronger H$\alpha$ emitters and a similar $11.13$ for the weaker emitters. We find more Mg\,II absorption around the stronger H$\alpha$ emitters in all three bins over this range (Fig.~\ref{fig:bgs_halpha}, left), and both lines of the doublet are deeper for the stronger emitters when we stack all pairs in this interval (right panel). Integrating the total excess over random points gives $0.912\pm0.088$ and $0.442\pm0.082$\,\AA\ for the high and low H$\alpha$ EW samples, respectively, and the difference is $0.470\pm0.119$\,\AA. We find no comparable enhancement at $100$--$398$\,kpc, with a difference of $-0.051\pm0.027$\,\AA.

The stronger H$\alpha$ emitters also tend to have a weaker $4000$\,\AA\ break, accounting for $73\%$ ($27\%$) of the pairs below (above) the median $D_n(4000)$ at $25$--$100$\,kpc. We therefore compare the H$\alpha$ samples separately in each half of the $D_n(4000)$ distribution. The excess Mg\,II absorption around the stronger H$\alpha$ emitters is larger by $0.52\pm0.18$\,\AA\ for galaxies with a weaker break and similarly by $0.51\pm0.17$\,\AA\ for those with a stronger break.

We next test the contribution of individually detected Mg\,II systems to the difference between the full H$\alpha$ samples. We find a cataloged absorber within $1000$\,km\,s$^{-1}$ of the galaxy in $72$ of the $4398$ pairs at $25$--$100$\,kpc for the stronger emitters, and $34$ of the $4395$ for the weaker emitters. When we rank the $8793$ pairs by the SNR of the quasar spectrum, all $106$ matched pairs lie in the highest quartile. Omitting the matched pairs still leaves a difference of $0.362\pm0.113$\,\AA.

\subsection{Consistency and null tests}\label{sec:absorption_tests}

In this section, we describe the consistency and null tests we apply in our analysis. We begin with two effects that could bias the measured absorption, light from the foreground galaxies and our continuum correction. We then test how the difference between the two H$\alpha$ samples depends on our choice of galaxy--quasar pairs and weights, and compare our measurements with earlier ones. We end with two null tests, in which we extend the measurement to larger separations and shuffle the galaxy redshifts. Overall, we find that our main results hold in these tests, although the enhancement around the stronger H$\alpha$ emitters is smaller when we give all quasar spectra equal weight.

We first test our ELG measurements for contamination by foreground galaxy light by requiring an angular separation greater than $3''$. Only $15$ of $219$ ELG--quasar pairs survive in the $10$--$25$\,kpc bin, which we excluded from our fits. In the innermost bin we used in the fits ($25$--$40$\,kpc), this cut keeps $498$ of the $509$ pairs and leaves the Mg\,II absorption nearly unchanged ($2.48$ to $2.46$\,\AA).

We next test whether the continuum correction biases the measured absorption. For instance, if $L_i<1$, Eq.~(\ref{eq:local_corr}) adds $1-L_i$ to both the flux in the line and the continuum, reducing the fractional line depth. We quantify this effect by adding synthetic Mg\,II doublets of known strength to the quasar spectra~\citep[for a related test, see Ref.][]{Perez-Rafols:2014zxa}. We use Gaussian optical depth profiles with a velocity dispersion of $100$\,km\,s$^{-1}$ for both lines, set the peak optical depth of the stronger line to twice that of the weaker line, and take $W_{\rm Mg\,II}=0.1$\,\AA\,$(r_p/100\,{\rm kpc})^{-1}$.

Before rebinning, we multiply the quasar flux and its uncertainty by the transmission of the synthetic doublet at the galaxy redshift. We use the original template, normalizations, and weights, and keep the same velocity bins in each spectrum before and after adding the doublet. The random stack cancels when we subtract the original measurement from the one with added absorption. The fraction recovered is the increase in $\langle W_X\rangle$ divided by $W_X$ measured from the stacked synthetic doublets.

Averaging over bins with at least $200$ pairs using the inverse jackknife covariance, we recover $(99.8\pm0.2)\%$ of the input signal for a $2\%$ subset of LRGs at $100$--$1585$\,kpc and $(102.8\pm0.2)\%$ for BGS at $10$--$1585$\,kpc. We repeat the test separately for the two BGS samples in the H$\alpha$ comparison, and find that the continuum correction biases their difference at $25$--$100$\,kpc by only $0.005\pm0.002$\,\AA. The $2.8\%$ excess for the full BGS sample is smaller than the $7\%$ error on $A_1$, and we apply no correction to the measured profiles.

For BGS, we test whether the enhancement in Mg\,II absorption around the stronger H$\alpha$ emitters is driven by the closest pairs. Restricting the measurement to $40$--$100$\,kpc, we find a difference of $0.38\pm0.11$\,\AA, compared with $0.47\pm0.12$\,\AA\ over $25$--$100$\,kpc. We also check the effect of including galaxies with zero H$\alpha$ EW. Excluding the $1193$ such pairs at $25$--$100$\,kpc, we find that the difference is little changed at $0.430\pm0.134$\,\AA.

In order to test how the weights of noisy spectra affect the H$\alpha$ comparison, we repeat the measurement with equal quasar weights. At $25$--$100$\,kpc, the difference falls from $0.47\pm0.12$ to $0.24\pm0.14$\,\AA. Keeping equal weights but requiring a continuum SNR of $s\geq3$, we recover nearly the original difference, $0.43\pm0.12$\,\AA. The difference for galaxies with a stronger $4000$\,\AA\ break is consistent with zero when we give all quasar spectra equal weight.

Several stacking analyses report the combined rest-frame equivalent width of the two Mg\,II lines~\citep{SDSS-III:2013rno,Lan:2018oqe,Chen:2025DESIMgII}. For comparison, we integrate $1-\bar F$ in place of $-\ln\bar F$ in Eq.~(\ref{eq:W}) over our original velocity window for both the galaxy and random stacks. Recomputing the covariance and refitting the three profiles, we find one-halo amplitudes $4$--$7\%$ smaller, with SNR ranging from $13.0$ to $15.6$. We recover the same factor of two in BGS at $25$--$100$\,kpc, with excess equivalent widths of $0.861\pm0.084$ and $0.430\pm0.080$\,\AA\ for the stronger and weaker H$\alpha$ emitters, respectively.

We can also compare the integrated effective optical depth directly with measurements around galaxies in the CMASS sample of the Baryon Oscillation Spectroscopic Survey~\citep{Perez-Rafols:2014zxa}. We use the CMASS profile obtained with the same mean subtraction method for the continuum and adopt the same radial bins for DESI LRGs at $0.4<z_g<0.6$. Although the galaxy selections differ, the profiles agree within the quoted uncertainties in the three bins spanning $71$--$200$\,kpc, while at $200$--$283$\,kpc, we find $0.156\pm0.043$\,\AA\ compared with $0.317\pm0.058$\,\AA\ for CMASS.

In order to compare with the LRG measurements of \citet{Wu:2026DESIAzimuth}, we integrate $1-\bar F$ over $2792.6$--$2807.3$\,\AA\ in the galaxy and random stacks separately. At $0.77$--$1$\,Mpc, we find $44\pm3$\,m\AA\ for LRGs, compared with their $27$\,m\AA. We estimate an uncertainty of about $2$\,m\AA\ on their measurement from their Fig.~3. Our values are also larger at smaller separations, down to $30$\,kpc. Matching the integration window thus does not resolve the difference. Both analyses use DESI DR1 but differ in pair selection, weighting, continuum fitting and random subtraction, and we have not identified the origin of the difference. For ELGs, we also find larger equivalent widths near $1$\,Mpc than reported by \citet{Wu:2025DESIMgII}. In this case, the comparison is approximate since the radial bins and redshift ranges differ.

An error in $W_X^{\rm ran}$ would shift all bins of a given profile by the same amount. We test for such an offset by extending the measurement to $100$\,Mpc for random subsamples of $2\%$ of the LRGs and ELGs, again using the random stack at $1$--$16$\,Mpc. At $25$--$100$\,Mpc, the excess is consistent with zero for ELGs ($\chi^2=3.1$ for three bins), but not for LRGs ($\chi^2=13.6$). We therefore increase the LRG subsample to $10\%$, and find that the excess decreases with separation. Extrapolating our fit to the LRG profile, we expect a similar decline due to neighboring halos, and after we subtract this contribution, the remaining offset of $-0.40\pm0.38$\,m\AA\ is consistent with zero and much smaller than the difference from \citet{Wu:2026DESIAzimuth} at $0.77$--$1$\,Mpc.

Finally, we use the $2\%$ subsamples to test whether the two-halo signal disappears, as it should, when we keep the angular positions fixed and shuffle galaxy redshifts within each Galactic cap~\citep[see also][]{Fresco:2024uvx,Harvey:2026dic}. We fit the two-halo term alone at $1$--$16$\,Mpc. With the original redshifts, we find $A_2=9.7\pm1.6$\,m\AA\ for LRGs and $7.3\pm1.2$\,m\AA\ for ELGs, while the amplitudes from $100$ shuffles scatter around zero and none exceeds $3.4$\,m\AA\ in either subsample.

\section{Discussion and Conclusions}\label{sec:discussion}

We have measured the mean excess Mg\,II absorption around three samples of DESI DR1 galaxies using background quasar spectra. From the joint fit to the one- and two-halo terms, we measure the contribution of the host halo with SNR of $13.7$, $15.3$ and $12.5$ for BGS, LRGs and ELGs, respectively, and the contribution of neighboring halos with SNR of $5.3$, $21.0$ and $32.3$. In all three samples, neighboring halos contribute less than $10\%$ of the fitted absorption averaged over $25$--$100$\,kpc (Fig.~\ref{fig:mean_profiles}).

The comparison of LRGs and ELGs is sensitive to the redshift ranges of the two samples. We find stronger absorption around ELGs than around LRGs at $25$--$40$\,kpc in the full samples, while for subsamples at similar mean redshifts, the measurements agree within the uncertainties at these separations and we find stronger absorption around LRGs at $100$--$158$\,kpc, as in the full samples. The slower decline with separation around LRGs may in part reflect their higher stellar masses~\citep{Chen:2025DESIMgII}. Using galaxy properties inferred from optical colors, H.-W.~\citet{Chen:2010aw} found that the extent of the gas at fixed $W_{2796}$ increases with stellar mass and, more weakly, with the star formation rate per unit stellar mass. Other analyses of DESI quasar spectra find shallower Mg\,II absorption profiles around galaxies of higher stellar mass~\citep{Chen:2026CoolCGM,Kong:2026Multiphase}.

With BGS, we can study how the absorption depends on star formation by comparing galaxies with different H$\alpha$ EWs at similar stellar mass and redshift. We find about twice as much Mg\,II absorption around the stronger emitters at $25$--$100$\,kpc, with no comparable enhancement at $100$--$398$\,kpc. Stacking spectra of background galaxies, \citet{Bordoloi:2011wc} also found stronger Mg\,II absorption within $50$\,kpc of blue galaxies than of red galaxies with similar stellar masses. \citet{Lan:2018oqe} found stronger Mg\,II absorption within $50$\,kpc of the more rapidly star-forming galaxies when they split their ELG sample by star formation rate, while the two profiles agreed within the uncertainties at larger separations. Using [O\,II] luminosities to infer star formation rates for DESI ELGs, Z.~\citet{Chen:2025DESIMgII} found that the dependence on star formation rate at small separations persists at fixed stellar mass.

The stronger H$\alpha$ emitters also tend to have a weaker $4000$\,\AA\ break, indicative of a larger contribution from young stars. We split the sample at the median $D_n(4000)$ to see whether the enhancement is confined to galaxies with a weak break. When we give more weight to quasar spectra with higher continuum SNR, as in our main results, we find nearly the same enhancement in both halves, while with equal weights, it is smaller, particularly for galaxies with a strong break.

H.-W.~\citet{Chen:2010aw} found little evidence that $W_{2796}$ along individual sightlines varies with H$\alpha$ EW at a given projected separation. Even if individual absorbers have similar strengths, we can measure more absorption in the stack if a larger fraction of sightlines show Mg\,II around the stronger emitters~\citep{Chen:2017Massive}. \citet{Huang:2021MgII} measured the Mg\,II covering fraction, i.e., the fraction of sightlines with $W_{2796}$ at or above a specified minimum. They used an aperture that scales with galaxy luminosity and separated star-forming from quiescent galaxies at an H$\alpha$ EW of $5$\,\AA. For isolated galaxies with $\log_{10}(M_\star/M_\odot)$ between $10.4$ and $10.7$, they found covering fractions of $0.64\pm0.10$ for star-forming galaxies and $0.29\pm0.13$ for quiescent galaxies, suggesting that a higher covering fraction around the stronger emitters could contribute to the difference in our stacks. \citet{Chang:2025fnu} also found absorbers with $W_{2796}\geq1$\,\AA\ more often within about $100$\,kpc of DESI LRGs with enhanced star formation than of quiescent LRGs, but no significant difference at $0.4$--$1$\,\AA~\citep[see also][]{Lan:2014una}.

We find cataloged Mg\,II absorbers about twice as often around the stronger H$\alpha$ emitters with our median split in H$\alpha$ EW. These systems alone cannot account for the difference in our stacks, which persists when we exclude the matched pairs. All the matches fall in the highest quartile of quasar SNR. The remaining absorption may include strong lines missed in noisy spectra as well as weak lines~\citep{Chen:2018COSLRG,Napolitano:2023mly}. We therefore cannot infer the covering fraction directly from the fraction of pairs with a catalog match~\citep{Huang:2016LRG,Chang:2025fnu}. To estimate it as in \citet{Huang:2021MgII}, we would count a sightline without a detection only if the noise in the quasar spectrum was low enough to detect a line with $W_{2796}=0.3$\,\AA\ at the galaxy redshift.

Twice as much Mg\,II absorption need not imply twice as much cool gas. For saturated lines, for example, a larger spread in velocity can increase the equivalent width at fixed column density~\citep{Lan:2018oqe}. The mean absorption alone cannot tell us whether the gas is flowing into or out of a galaxy~\citep{Chen:2010aw,Bordoloi:2011wc,Lopez:2011pz}. 

In a complementary study, \citet{AnandHadzhiyska:2026} measure Mg\,II absorption around DESI DR1 galaxies using spectra of background galaxies as well as quasars. They also measure several other absorption lines, including Fe\,II and C\,IV. We measure the excess equivalent width of the Mg\,II doublet using their radial bins and integration window in order to compare the two analyses of quasar spectra. Our central values are within $6\%$ of theirs in each of the three bins from $30$ to $200$\,kpc for both foreground LRGs and ELGs, despite differences in pair selection and continuum fitting. 

By stacking the spectra of background ELGs, \citet{AnandHadzhiyska:2026} recover a mean Mg\,II absorption profile around LRGs similar to those measured with quasars in both studies. Their sample contains nearly four times as many LRG--ELG pairs as LRG--quasar pairs at $15$--$100$\,kpc. As they point out, the spatial extent of background galaxies also offers a way to study the structure of the absorbing gas. A quasar probes a narrow sightline, whereas light from different parts of a background galaxy samples neighboring sightlines through the foreground halo~\citep{Rubin:2018PRIMUS}. Averaging over these sightlines at fixed $r_p$ can reduce the scatter in equivalent width among individual spectra with little change in the mean. \citet{Rubin:2018Coherence} modeled how the scatter in $W_{2796}$ depends on the size of the background source. They used the observed scatter to place a lower limit on the distance over which neighboring sightlines show similar Mg\,II absorption around star-forming galaxies.

Last, the kSZ effect probes free electrons even in gas too highly ionized to show appreciable Mg\,II absorption~\citep{AtacamaCosmologyTelescope:2020wtv,Hadzhiyska:2024qsl}. Assuming optically thin absorption, \citet{AnandHadzhiyska:2026} infer that the ratio of the mean Mg\,II and electron column densities around LRGs falls by a factor of about three from $15$--$50$ to $300$--$500$\,kpc. Since the $1.6'$ beam of the Atacama Cosmology Telescope spans about $700$\,kpc at $z\simeq0.7$, they extrapolate the electron profile inward.

We can also compare the shapes of the observed profiles without converting either signal to a column density. We use the kSZ measurements of \citet{RiedGuachalla:2025byu} around LRGs from DESI DR1. At each aperture radius they integrate the temperature fluctuation over a disk centered on the galaxy and subtract the integral over an adjacent ring of equal area~\citep{AtacamaCosmologyTelescope:2020wtv}. We convert projected separations to angles at their mean LRG redshift, $z=0.74$, smooth our Mg\,II profile with the $1.6'$ beam, and apply the same aperture filter to the smoothed Mg\,II profile, which includes absorption from neighboring halos.

If the profiles have the same shape, both signals should change by the same factor as we vary the aperture radius. We normalize each signal to unity at $2.25'$ ($1.0$\,Mpc) for illustration, and at $1'$ ($0.45$\,Mpc), we find $0.22$ for Mg\,II and estimate $0.11$ for the kSZ signal from Fig.~8 of Ref.~\cite{RiedGuachalla:2025byu}. The larger relative signal at $1'$ suggests that Mg\,II absorption is more centrally concentrated on these scales (although note that the two analyses select and weight the LRGs differently). A decline in the Mg\,II covering fraction or metallicity with distance could contribute to this difference~\citep{Chen:2017Massive,AnandHadzhiyska:2026}.

With sufficient angular resolution, we could test whether the kSZ signal around BGS galaxies~\citep{RiedGuachalla:2025byu} also depends on H$\alpha$ EW at $25$--$100$\,kpc~\citep[for related thermal SZ measurements, see][]{Das:2025bye,Das:2026khb}. These observations can help constrain how galaxies exchange gas with the cosmic web. Understanding this exchange is central to explaining how galaxies sustain star formation and how baryonic feedback modifies the clustering of matter. In upcoming papers, we will explore other signatures of halo gas in line absorption and emission and their implications for star formation and baryonic feedback.

\begin{acknowledgments}
We thank Hsiao-Wen Chen, Simone Ferraro, Boryana Hadzhiyska, Kenneth Lanzetta, Calvin Leung, Crystal Martin, Noah Sailer, and David Schlegel for very useful discussions. We also thank Hsiao-Wen Chen and Simone Ferraro for their very useful comments on the manuscript, and Kenneth Lanzetta and Calvin Leung for helpful and fruitful discussions on H$\alpha$ emission. We thank Crystal Martin for guiding discussions at the beginning of this project.
SCH was supported by the P.~J.~E.~Peebles Fellowship at Perimeter Institute. Research at Perimeter Institute is supported by the Government of Canada through Industry Canada and by the Province of Ontario through the Ministry of Research \& Innovation. SCH acknowledges support from grant NSF PHY-2309135 to the Kavli Institute for Theoretical Physics (KITP), where this work was initiated. Part of this work was performed at the Aspen Center for Physics, which is supported by National Science Foundation grant PHY-2210452. 

This research used data obtained with the Dark Energy Spectroscopic Instrument (DESI). DESI construction and operations is managed by the Lawrence Berkeley National Laboratory. This material is based upon work supported by the U.S. Department of Energy, Office of Science, Office of High-Energy Physics, under Contract No. \mbox{DE--AC02--05CH11231}, and by the National Energy Research Scientific Computing Center, a DOE Office of Science User Facility under the same contract. Additional support for DESI was provided by the U.S. National Science Foundation (NSF), Division of Astronomical Sciences under Contract No. AST-0950945 to the NSF's National Optical-Infrared Astronomy Research Laboratory; the Science and Technology Facilities Council of the United Kingdom; the Gordon and Betty Moore Foundation; the Heising-Simons Foundation; the French Alternative Energies and Atomic Energy Commission (CEA); the National Council of Humanities, Science and Technology of Mexico (CONAHCYT); the Ministry of Science and Innovation of Spain (MICINN), and by the DESI Member Institutions: \href{https://www.desi.lbl.gov/collaborating-institutions}{\nolinkurl{www.desi.lbl.gov/collaborating-institutions}}. The DESI collaboration is honored to be permitted to conduct scientific research on I'oligam Du'ag (Kitt Peak), a mountain with particular significance to the Tohono O'odham Nation. Any opinions, findings, and conclusions or recommendations expressed in this material are those of the author(s) and do not necessarily reflect the views of the U.S. National Science Foundation, the U.S. Department of Energy, or any of the listed funding agencies.

This research uses services or data provided by the SPectra Analysis and Retrievable Catalog Lab (SPARCL) and the Astro Data Lab~\citep{Fitzpatrick:2014DataLab,Nikutta:2020DataLab}, which are both part of the Community Science and Data Center (CSDC) Program of NSF NOIRLab. NOIRLab is operated by the Association of Universities for Research in Astronomy (AURA), Inc. under a cooperative agreement with the U.S. National Science Foundation.

SCH used AI models, mainly Claude Opus~5.5 (Anthropic) and GPT-6.3-astra (OpenAI), to assist with code development, explore public data, check the literature, as well as edit and check the manuscript. SCH  takes full responsibility for its content.
\end{acknowledgments}

\setstretch{0.90}\bibliography{absorption_line_measurements}
\end{document}